\pdfoutput=1
\documentclass[runningheads,envcountsame,envcountsect]{llncs}

\usepackage[T1]{fontenc}
\usepackage[utf8]{inputenc}
\usepackage{amsmath,amssymb}
\usepackage{cite}
\usepackage{algorithm}
\usepackage[noend]{algpseudocode}
\usepackage{microtype}
\usepackage[hidelinks]{hyperref}

\hypersetup{
  hypertexnames=false,
  pdftitle={EFX Allocations of Chores for Three Agents with Cost Matrices of
    Rank at Most Two},
  pdfauthor={Xinkai Zhang},
  pdfkeywords={fair division; indivisible chores; EFX; three agents;
    low-rank costs}
}

\newcommand{\Solve}{\textup{\textproc{Solve}}}
\newcommand{\Reinsert}{\textup{\textproc{Reinsert}}}
\newcommand{\Rebuild}{\textup{\textproc{Rebuild}}}
\newcommand{\condK}{\ensuremath{(\mathcal{K})}}
\algrenewcommand\algorithmiccomment[1]{\hfill$\triangleright$ #1}

\begin{document}

\title{EFX Allocations of Chores for Three Agents
  \texorpdfstring{\\}{} with Cost Matrices of Rank at Most Two}
\titlerunning{EFX for Three Agents with Cost Matrices of Rank Two}

\author{Xinkai Zhang}
\authorrunning{X. Zhang}
\institute{Renmin University of China, Beijing, China\\
  \email{zhangxinkai413@ruc.edu.cn}}

\maketitle

\begin{abstract}
We study EFX allocations of indivisible chores among three agents with
nonnegative additive costs. We show that an EFX allocation exists, for any
number $m$ of chores, whenever the $3\times m$ cost matrix has rank at most
two; this includes all instances in which the costs of one agent are a
positive linear combination of the costs of the other two. The result follows
from a more general sufficient condition, which is invariant under scaling the
costs of each agent and is inherited by subsets of the chores: the agents can
be named $a$, $b$, $c$ so that, for all disjoint sets $U$ and $V$ of chores, if
both $a$ and $b$ find $U$ strictly costlier than $V$ even after removing their
cheapest chore from $U$, then $c$ does not find $U$ cheaper than $V$. The proof
is constructive and gives an algorithm that uses $O(m^2)$ arithmetic
operations. It sets aside a cheapest chore of each agent together with the
chores that are cheap for $c$, solves the remaining instance recursively, and
inserts the chores that were set aside one at a time. When an insertion step
fails, the condition gives enough structure to rebuild the allocation and to
find an EFX allocation among a constant number of candidates. The rank
condition does not suffice for four or more agents, since the counterexamples
of He and Tao have only two types of agents.

\end{abstract}

\section{Introduction}
\label{sec:introduction}

Envy-freeness up to any item (EFX) is one of the central fairness notions for
dividing indivisible items~\cite{CaragiannisEtAl2019}. For chores, an
allocation is EFX if no agent envies another agent's bundle once any single
chore is removed from its own bundle. For additive costs, EFX allocations of
chores need not exist when there are four or more agents: He and Tao gave
counterexamples for every $n\geq4$~\cite{HeTao2026}. For three agents the
question is open. Kobayashi, Mahara, and Sakamoto proved existence whenever the
number $m$ of chores is at most twice the number of
agents~\cite{KobayashiMaharaSakamoto2025}, which for three agents means
$m\leq6$, and the author extended this to $m\leq8$ with computer
assistance~\cite{Zhang2026}. For an arbitrary number of chores, existence for
three agents is known only under structural assumptions on the costs, for
instance that two of the agents order the chores in the same
way~\cite{KobayashiMaharaSakamoto2025}, or that there are only two types of
chores~\cite{AzizEtAl2023}.

We describe an instance with three agents by its $3\times m$ cost matrix, with
one row for each agent and one column for each chore. Several existence
results, for goods as well as for chores, bound the number of distinct rows or
columns of this matrix, that is, the number of types of agents or of
chores~\cite{Mahara2023,HVEtAl2025,AzizEtAl2023}. In this paper we bound the
rank instead. A matrix with at most two distinct rows, or with at most two
distinct columns, has rank at most two, but a matrix of rank two can have three
distinct rows, none of which is a multiple of another.

\subsection{Results}
\label{subsec:results}

There are three agents and a finite set $M$ of $m$ indivisible chores. To keep
formulas short, we use the name of an agent also for its cost function: agent
$i$ has a cost $i(g)\geq0$ for each chore $g$, and costs are additive,
$i(S)=\sum_{g\in S}i(g)$ for $S\subseteq M$. An allocation is a partition of
$M$ into three bundles, one for each agent. It is EFX if
$i(X_i\setminus\{g\})\leq i(X_j)$ for all agents $i$ and $j$ and every chore
$g\in X_i$, where $X_i$ and $X_j$ are the bundles of $i$ and $j$.

\begin{theorem}
\label{thm:rank}
If the cost matrix of an instance with three agents has rank at most two, then
the instance has an EFX allocation. Such an allocation can be computed with
$O(m^2)$ arithmetic operations and comparisons.
\end{theorem}

The rank is at most two exactly when one agent has only zero costs, or two
agents have proportional costs, or the costs of one agent are a positive linear
combination of the costs of the other two
(Proposition~\ref{prop:rank}). The first case is easy. In the second case,
scaling the costs of one agent, which does not change which allocations are
EFX, makes two agents identical, and this case is covered by the result
of~\cite{KobayashiMaharaSakamoto2025} for instances in which all agents but one
order the chores in the same way. The third case is new; we discuss the
relation to known results in Section~\ref{sec:discussion}.

We prove Theorem~\ref{thm:rank} through a condition that does not mention the
rank. For an agent $i$ and a set $S$ of chores let
\[
  \tau_i(S)=i(S)-\min_{g\in S}i(g)\quad\text{if } S\neq\varnothing,
  \qquad
  \tau_i(\varnothing)=0,
\]
be the cost of $S$ for $i$ after $i$'s cheapest chore in $S$ is removed. When
the agents are named $a$, $b$, and $c$, we say that they satisfy
\emph{condition~\condK} if, for all disjoint sets $U,V\subseteq M$,
\begin{equation}
  \tau_a(U)>a(V)\ \text{ and }\ \tau_b(U)>b(V)
  \quad\Longrightarrow\quad
  c(U)\geq c(V).
  \tag{$\mathcal{K}$}
  \label{eq:K}
\end{equation}
In words, if $a$ and $b$ both find $U$ strictly costlier than $V$ even after
removing their cheapest chore from $U$, then $c$ does not find $U$ cheaper than
$V$. The premise uses the reduced costs $\tau_a(U)$ and $\tau_b(U)$, while the
conclusion uses the full cost $c(U)$.

\begin{theorem}
\label{thm:K}
If the three agents can be named $a$, $b$, $c$ so that condition~\condK{}
holds, then the instance has an EFX allocation. Given such a naming,
Algorithm~\ref{alg:main} computes one with $O(m^2)$ arithmetic operations and
comparisons.
\end{theorem}

Condition~\condK{} does not change when the costs of an agent are multiplied by
a positive number, and if it holds for $M$, then it holds for every subset of
$M$ (Lemma~\ref{lem:hereditary}). If the cost matrix has rank at most two, then
\condK{} holds for a suitable naming (Proposition~\ref{prop:rank}), so
Theorem~\ref{thm:rank} follows from Theorem~\ref{thm:K}. Condition~\condK{}
also holds for some cost matrices of rank three, for instance when $c$ is close
to $a+b$ (Proposition~\ref{prop:approx}).

Theorem~\ref{thm:rank} does not extend to four or more agents. The
counterexamples of He and Tao~\cite{HeTao2026} have only two types of agents,
so their cost matrices have only two distinct rows and hence rank at most two
(Section~\ref{sec:discussion}).

\subsection{Overview of the Proof}
\label{subsec:overview}

The proof of Theorem~\ref{thm:K} is an induction on the number of chores, which
we present as a recursive algorithm. We fix a naming that satisfies \condK; by
Lemma~\ref{lem:hereditary}, the instance restricted to any subset of the chores
satisfies \condK{} as well.

If some chore is a cheapest chore of two agents, we remove it, solve the
remaining instance, and put the chore back. For three agents this step is a
special case of an insertion lemma of Kobayashi, Mahara, and
Sakamoto~\cite[Lemma~4.2]{KobayashiMaharaSakamotoArXiv}; we include a short
proof (Lemma~\ref{lem:shared}).

Otherwise we choose a cheapest chore $x$ of $a$, a cheapest chore $y$ of $c$,
and a cheapest chore $z$ of $b$; these three chores are distinct, and we call
them the \emph{markers}. Starting from the set $T$ of the markers, we
repeatedly move into $T$ a remaining chore that is cheapest for $c$, as long as
its cost for $c$ is smaller than $c(T)$. Afterwards every chore of the
\emph{core} $G=M\setminus T$ costs at least $c(T)$ for $c$. We solve the core
recursively and insert the chores of $T$ one at a time, in order of
nonincreasing cost for $c$. Each new chore is added either to the bundle of $c$
or to the bundle that $c$ finds cheaper among the other two, and the bundles
may be reassigned. Since the new chore is the cheapest chore so far for $c$,
this keeps $c$ satisfied, and a step fails only if $a$ and $b$ both reject the
two bundles that $c$ can take.

The main part of the proof deals with a failed step. Using \condK, we first
show that $c$ would then accept every bundle of the core allocation; we say
that its partition is \emph{balanced} for $c$ (Lemma~\ref{lem:blocked}). We
then rebuild the allocation from this partition. We put the chores that were
moved into $T$ back in the reverse order, each into a bundle that is cheapest
for $c$, which keeps the partition balanced for $c$, and finally try all $3^3$
ways to add the three markers and all $3!$ assignments of the bundles to the
agents. Suppose that none of these $162$ allocations is EFX. Then a case
analysis of a few of them, together with \condK, shows that the rebuilt
partition has a unique cheapest bundle $R$ for $c$, and that $a$ and $b$ both
find each of the other two bundles strictly costlier than $R$ together with
the markers, even after removing their cheapest chore from it
(Lemma~\ref{lem:markers}). Condition~\condK{} also implies that the chore that
was put back last lies in $R$, so the statement remains true after this chore
is moved from $R$ to the side of the markers (Lemma~\ref{lem:propagate}).
Repeating this, we arrive at the partition of the core allocation, where it
says that $a$ and $b$ both accept only the bundle $R$. This is impossible,
because $a$ and $b$ hold different bundles of an EFX allocation
(Lemma~\ref{lem:core}).

Each level of the recursion uses $O(m)$ operations, and there are at most $m$
levels.

\subsection{Related Work}
\label{subsec:related}

\paragraph{EFX for additive chores.}
Kobayashi, Mahara, and Sakamoto~\cite{KobayashiMaharaSakamoto2025} proved, with
a matching-based approach, that EFX allocations of additive chores exist when
$m\leq2n$, when all agents but one order the chores in the same way, and for
three agents with personalized bi-valued costs. The case of identically
ordered agents had been solved by Li, Li, and Wu~\cite{LiLiWu2022}, who adapted
an envy-cycle algorithm of Bhaskar, Sricharan, and
Vaish~\cite{BhaskarSricharanVaish2021}. Aziz, Lindsay, Ritossa, and
Suzuki~\cite{AzizEtAl2023} proved existence for any number of agents when
there are only two types of chores. For three agents, the
author~\cite{Zhang2026} proved existence for seven and eight chores with the
help of SMT solvers. On the negative side, Christoforidis and
Santorinaios~\cite{ChristoforidisSantorinaios2024} gave instances with
superadditive costs and no EFX allocation, and He and Tao~\cite{HeTao2026}
gave additive instances without EFX allocations for every $n\geq4$; their
costs take three values, and their instances have two types of agents and
three types of chores. For approximate EFX, Garg, Murhekar, and
Qin~\cite{GargMurhekarQin2025} proved that constant-factor EFX allocations of
chores exist, and Garg and Murhekar~\cite{GargMurhekar2026} improved the factor
to~$2$.

\paragraph{Goods and types of agents.}
For goods, EFX allocations exist when all agents have the same
valuation~\cite{PlautRoughgarden2020}, for three agents with additive
valuations~\cite{ChaudhuryGargMehlhorn2024}, and for any number of agents with
at most two~\cite{Mahara2023} or three~\cite{HVEtAl2025} types of additive
valuations. As He and Tao point out~\cite{HeTao2026}, their counterexamples
show that chores behave differently: two types of agents do not guarantee EFX
allocations of chores when $n\geq4$. For three agents, two types of agents
give a cost matrix of rank at most two, and Theorem~\ref{thm:rank} shows that
the weaker restriction on the rank already guarantees EFX allocations.

\paragraph{Organization.}
Section~\ref{sec:preliminaries} introduces partitions, allocations and two
basic lemmas. Section~\ref{sec:condition} studies condition~\condK{} and shows
that rank at most two implies it. Section~\ref{sec:algorithm} describes the
algorithm, Section~\ref{sec:correctness} proves that it returns an EFX
allocation, and Section~\ref{sec:time} bounds its running time and completes
the proofs of Theorems~\ref{thm:rank} and~\ref{thm:K}.
Section~\ref{sec:discussion} discusses the results and open questions.

\section{Preliminaries}
\label{sec:preliminaries}

Throughout, there are three agents with nonnegative additive costs over a
finite set $M$ of $m$ chores, and we use the notation of
Section~\ref{subsec:results}; in particular, $i(S)$ is the cost of $S$ for agent
$i$, and $\tau_i(S)$ is the cost of $S$ for $i$ after removing $i$'s cheapest
chore in $S$. When a statement singles out one agent, the agents are named $a$,
$b$, and $c$. Two facts follow directly from the definition of $\tau_i$: for
every agent $i$ and every $S\subseteq M$,
\begin{equation}
  0\leq\tau_i(S)\leq i(S),
  \label{eq:tau-bound}
\end{equation}
and if $e\in M\setminus S$ satisfies $i(e)\leq i(g)$ for every $g\in S$, then
\begin{equation}
  \tau_i(S\cup\{e\})=i(S).
  \label{eq:tau-add}
\end{equation}

\begin{definition}[Partitions and allocations]
\label{def:allocation}
Let $S\subseteq M$. A \emph{partition} of $S$ is an ordered triple
$Q=(P_1,P_2,P_3)$ of pairwise disjoint, possibly empty sets with
$P_1\cup P_2\cup P_3=S$; the sets $P_1,P_2,P_3$ are the \emph{bundles} of $Q$.
An agent $i$ \emph{accepts} a bundle $P$ of $Q$ if $\tau_i(P)\leq i(P')$ for
both other bundles $P'$ of $Q$. An \emph{allocation} of $S$ is a partition of
$S$ together with an \emph{assignment}, that is, a bijection from the agents
to the bundles; an agent \emph{holds} or \emph{takes} the bundle assigned to
it. An allocation is \emph{EFX} if every agent accepts the bundle it holds.
\end{definition}

Whether an agent accepts a bundle depends only on the partition, not on the
assignment. When a chore $e$ is added to a bundle, we regard the result as the
same bundle, with the same index; thus a partition of $S$ becomes a partition
of $S\cup\{e\}$, and an allocation keeps its assignment.

\begin{remark}[Standard form of EFX]
\label{rem:standard}
For a nonempty set $P$, additivity gives
$\max_{g\in P}i(P\setminus\{g\})=\tau_i(P)$. Hence an allocation in which each
agent $i$ holds $X_i$ is EFX in the sense of Definition~\ref{def:allocation}
if and only if $i(X_i\setminus\{g\})\leq i(X_j)$ for all agents $i,j$ and every
$g\in X_i$. This is the definition in Section~\ref{subsec:results} and the
usual definition of EFX for additive chores~\cite{KobayashiMaharaSakamoto2025}.
Chores of cost zero take part in the removal, an agent with an empty bundle
satisfies the condition trivially, and so does every agent for $j=i$.
\end{remark}

\begin{lemma}
\label{lem:accept}
Let $Q$ be a partition and let $i$ be an agent.
\begin{enumerate}
\item[(a)] If $i(P)\leq i(P')$ for every bundle $P'$ of $Q$, then $i$ accepts
  $P$. In particular, $i$ accepts at least one bundle of $Q$.
\item[(b)] If $i$ accepts exactly one bundle $H$ of $Q$, then $i(H)<i(P)$ and
  $\tau_i(P)>i(H)$ for both other bundles $P$ of $Q$.
\item[(c)] If $i$ accepts a bundle $P$ of $Q$, then $i$ still accepts $P$
  after chores are added to the other bundles of $Q$.
\end{enumerate}
\end{lemma}

\begin{proof}
(a) By~\eqref{eq:tau-bound}, $\tau_i(P)\leq i(P)\leq i(P')$.
(b) By~(a), $i$ accepts every bundle of minimum cost for $i$, so $H$ is the only
such bundle, and $i(H)<i(P)$ for both other bundles $P$. Let $P$ be one of
them and $P''$ the third bundle. Since $i$ does not accept $P$, we have
$\tau_i(P)>\min\{i(H),i(P'')\}=i(H)$.
(c) Adding chores to the other bundles does not change $\tau_i(P)$ and does
not decrease the costs of the other bundles. \qed
\end{proof}

\begin{definition}[Balanced partitions]
\label{def:balanced}
A partition $Q$ is \emph{balanced for $c$} if $c$ accepts each of its three
bundles. A \emph{cheapest bundle of $Q$ for $c$} is a bundle whose cost for $c$
is minimum among the three bundles of $Q$.
\end{definition}

\begin{lemma}
\label{lem:balanced-add}
Let $Q$ be a partition of $S\subseteq M$ that is balanced for $c$, let
$h\in M\setminus S$ satisfy $c(h)\leq c(g)$ for every $g\in S$, and let $R$ be a
cheapest bundle of $Q$ for $c$. Adding $h$ to $R$ gives a partition of
$S\cup\{h\}$ that is balanced for $c$.
\end{lemma}

\begin{proof}
By~\eqref{eq:tau-add}, $\tau_c(R\cup\{h\})=c(R)$, which is at most the cost
for $c$ of each other bundle. Agent $c$ still accepts the other two bundles by
Lemma~\ref{lem:accept}(c). \qed
\end{proof}

\section{Condition \texorpdfstring{$(\mathcal{K})$}{(K)}}
\label{sec:condition}

In this section the agents are named $a$, $b$, $c$, and condition~\condK{} is
as in Section~\ref{subsec:results}. The condition is symmetric in $a$ and $b$.
If its premise holds for $U$ and $V$, then $\tau_a(U)>0$, so $U$ is nonempty.

\begin{lemma}
\label{lem:hereditary}
\begin{enumerate}
\item[(a)] If \condK{} holds for $M$, then it holds for every $M'\subseteq M$,
  with the costs restricted to $M'$.
\item[(b)] Multiplying the costs of an agent by a positive number changes
  neither whether \condK{} holds nor which allocations are EFX.
\end{enumerate}
\end{lemma}

\begin{proof}
(a) Condition~\condK{} for $M'$ concerns only pairs of disjoint subsets of
$M'$, which are also pairs of disjoint subsets of $M$, and the quantities
$\tau_i(U)$ and $i(V)$ do not depend on the ambient set.
(b) Each inequality in \condK{} and in Definition~\ref{def:allocation}
compares two quantities computed from the costs of a single agent, and both
sides are multiplied by the same positive number. \qed
\end{proof}

\begin{proposition}
\label{prop:rank}
The cost matrix has rank at most two if and only if one of the following
holds.
\begin{enumerate}
\item[(i)] Some agent has only zero costs.
\item[(ii)] No agent has only zero costs, and the costs of some agent are a
  multiple of the costs of another agent.
\item[(iii)] The costs of some agent are a linear combination, with positive
  coefficients, of the costs of the other two agents.
\end{enumerate}
Moreover, \condK{} holds if the agent named $c$ is chosen as follows and the
other two agents are named $a$ and $b$ in either order: in case~(i), an agent
with only zero costs; in case~(ii), one of two agents whose costs are multiples
of each other; in case~(iii), the agent whose costs are a positive linear
combination of the costs of the other two.
\end{proposition}

\begin{proof}
In each of the three cases, the rows of the cost matrix are linearly
dependent, so the rank is at most two. Conversely, suppose that the rank is at
most two, and that (i) and (ii) do not hold. Let $r_1,r_2,r_3$ be the rows.
They are nonzero, no two of them are proportional, and there is a nontrivial
relation $\lambda_1r_1+\lambda_2r_2+\lambda_3r_3=0$. If $\lambda_3=0$, then
$\lambda_1r_1=-\lambda_2r_2$ with $(\lambda_1,\lambda_2)\neq(0,0)$; as $r_1$
and $r_2$ are nonzero, both coefficients are nonzero and $r_1$ and $r_2$ are
proportional, a contradiction. So $\lambda_3\neq0$, and likewise
$\lambda_1,\lambda_2\neq0$. If all three coefficients had the same sign, then
each entry of $\lambda_1r_1+\lambda_2r_2+\lambda_3r_3$ would be a sum of
nonnegative terms, or of nonpositive terms, which vanishes only if all rows
are zero. So, after renumbering, $\lambda_3$ has the sign opposite to
$\lambda_1$ and $\lambda_2$, and $r_3=\alpha r_1+\beta r_2$ with
$\alpha=-\lambda_1/\lambda_3>0$ and $\beta=-\lambda_2/\lambda_3>0$. This is
case~(iii).

It remains to verify \condK. Let $U$ and $V$ be disjoint sets that satisfy the
premise. By~\eqref{eq:tau-bound}, $a(U)\geq\tau_a(U)>a(V)$ and
$b(U)\geq\tau_b(U)>b(V)$. In case~(i), $c(U)=0=c(V)$. In case~(ii), the costs
of $c$ are a multiple $\lambda>0$ of the costs of $a$ or of $b$; the multiple is
positive because both cost vectors are nonnegative and nonzero. So
$c(U)>c(V)$. In case~(iii), $c(g)=\alpha a(g)+\beta b(g)$ for every chore $g$,
with $\alpha,\beta>0$, so
$c(U)=\alpha a(U)+\beta b(U)>\alpha a(V)+\beta b(V)=c(V)$. \qed
\end{proof}

The next proposition gives a sufficient condition for \condK{} that tolerates
an error in the relation $c=a+b$.

\begin{proposition}
\label{prop:approx}
Suppose that, for some naming and after multiplying the costs of each agent by
a positive number,
\begin{equation}
  \sum_{g\in M}\bigl|a(g)+b(g)-c(g)\bigr|
  \leq\min_{g\in M}a(g)+\min_{g\in M}b(g).
  \label{eq:approx}
\end{equation}
Then condition~\condK{} holds for this naming.
\end{proposition}

\begin{proof}
By Lemma~\ref{lem:hereditary}(b), we may assume that~\eqref{eq:approx} holds
for the original costs. Let $U$ and $V$ be disjoint sets that satisfy the
premise of \condK. Then $U\neq\varnothing$ and
\[
  a(U)-a(V)>\min_{g\in U}a(g)\geq\min_{g\in M}a(g),
  \qquad
  b(U)-b(V)>\min_{g\in M}b(g).
\]
Let $\delta(g)=a(g)+b(g)-c(g)$ for every chore $g$. Then
\begin{align*}
  c(U)-c(V)
  &=\bigl(a(U)-a(V)\bigr)+\bigl(b(U)-b(V)\bigr)-\bigl(\delta(U)-\delta(V)\bigr)\\
  &>\min_{g\in M}a(g)+\min_{g\in M}b(g)-\sum_{g\in U\cup V}|\delta(g)|,
\end{align*}
which is nonnegative by~\eqref{eq:approx}. \qed
\end{proof}

For example, for three chores with costs $a=(1,2,3)$, $b=(3,2,1)$ and
$c=(5,4,4)$, the left-hand side of~\eqref{eq:approx} is $1$ and the right-hand
side is $2$, so \condK{} holds, while the cost matrix has determinant $-4$ and
hence rank three.

\section{The Algorithm}
\label{sec:algorithm}

In this section and the next, we fix a naming $a$, $b$, $c$ of the agents.
Algorithm~\ref{alg:main} consists of three procedures. The main procedure
$\Solve(S)$ is called on subsets $S$ of $M$, with the costs restricted to $S$,
and returns an allocation of $S$. When the naming satisfies \condK, so does
every subset $S$, by Lemma~\ref{lem:hereditary}(a).

\begin{algorithm}[tbp]
\caption{Computing an EFX allocation for a naming that satisfies \condK.}
\label{alg:main}
\begin{algorithmic}[1]
\Function{Solve}{$S$}
  \If{$S=\varnothing$}
    \State \Return three empty bundles, assigned to the agents in any way
  \EndIf
  \If{some $e\in S$ is a cheapest chore in $S$ of two agents}
    \State $Y\gets\Call{Solve}{S\setminus\{e\}}$
    \For{each bundle $P$ of $Y$ and each assignment}
      \State \textbf{if} adding $e$ to $P$ gives an EFX allocation
        \textbf{then} \Return it
        \label{line:shared}
    \EndFor
  \EndIf
  \State choose cheapest chores $x$ of $a$, $y$ of $c$, and $z$ of $b$ in $S$;
    $E\gets\{x,y,z\}$
  \State $T\gets E$; $k\gets0$
  \While{$S\setminus T\neq\varnothing$ and $\min_{g\in S\setminus T}c(g)<c(T)$}
    \label{line:peel}
    \State $k\gets k+1$; $h_k\gets$ a chore of $S\setminus T$ of minimum cost
      for $c$; $T\gets T\cup\{h_k\}$
  \EndWhile
  \State $X\gets\Call{Solve}{S\setminus T}$
  \State \Return \Call{Reinsert}{$X,T,(h_1,\ldots,h_k),E$}
\EndFunction
\Statex
\Function{Reinsert}{$X,T,(h_1,\ldots,h_k),E$}
  \State $Y\gets$ a copy of $X$
  \For{$t\in T$ in order of nonincreasing $c(t)$}
    \State $A\gets$ the bundle of $c$ in $Y$; let $L,H$ be the other two
      bundles, with $c(L)\leq c(H)$
    \If{$c(A)\leq c(L)$}
      \State add $t$ to $A$ \Comment{Lemma~\ref{lem:step}(a)}
    \Else
      \State add $t$ to $L$
      \If{some assignment that gives $A$ or $L$ to $c$ makes $Y$ EFX}
        \State reassign the bundles of $Y$ accordingly
          \Comment{Lemma~\ref{lem:step}(b)}
      \Else
        \State \Return \Call{Rebuild}{$X,(h_1,\ldots,h_k),E$}
          \Comment{Lemma~\ref{lem:step}(c)}
      \EndIf
    \EndIf
  \EndFor
  \State \Return $Y$
\EndFunction
\Statex
\Function{Rebuild}{$X,(h_1,\ldots,h_k),E$}
  \State $Q\gets$ the partition of $X$
  \For{$j=k,k-1,\ldots,1$}
    \State add $h_j$ to a cheapest bundle of $Q$ for $c$
  \EndFor
  \For{each way to add $x,y,z$ to bundles of $Q$ and each assignment}
    \State \textbf{if} the resulting allocation is EFX \textbf{then}
      \Return it
      \label{line:enumerate}
  \EndFor
\EndFunction
\end{algorithmic}
\end{algorithm}

$\Solve(S)$ first handles the empty set. If some chore $e\in S$ is a cheapest
chore in $S$ of two agents, it solves $S\setminus\{e\}$ recursively and tries
the $3\cdot3!=18$ ways to add $e$ to a bundle and assign the bundles
(line~\ref{line:shared}). Otherwise no chore of $S$ is a cheapest chore in $S$
of two agents, so the cheapest chores $x$ of $a$, $y$ of $c$, and $z$ of $b$
are distinct; in particular $|S|\geq3$. We call them the \emph{markers}.
Starting from $T=E=\{x,y,z\}$, $\Solve$ \emph{peels} chores: as long as some
chore outside $T$ costs less than $c(T)$ for $c$, it moves such a chore of
minimum cost for $c$ into $T$ (line~\ref{line:peel}). The peeled chores
$h_1,\ldots,h_k$ are recorded in the order in which they are peeled. The
\emph{core} $S\setminus T$ is solved recursively, and $\Reinsert$ puts the
chores of $T$ back.

$\Reinsert$ inserts the chores of $T$ into a copy $Y$ of the core allocation
$X$, in order of nonincreasing cost for $c$, with ties broken arbitrarily. Let
$A$ be the bundle of $c$, and let $L$ and $H$ be the other two bundles, with
$c(L)\leq c(H)$. If $c(A)\leq c(L)$, the new chore $t$ is added to $A$.
Otherwise $t$ is added to $L$, and $\Reinsert$ looks for an assignment that
gives $A$ or $L\cup\{t\}$ to $c$ and makes the allocation EFX. If there is
none, the step \emph{fails}, and $\Reinsert$ calls $\Rebuild$.

$\Rebuild$ starts again from the partition of $X$. It puts the peeled chores
back in the reverse order $h_k,\ldots,h_1$, each into a cheapest bundle for $c$,
and then tries all $3^3=27$ ways to add the three markers to the bundles
together with all $3!=6$ assignments (line~\ref{line:enumerate}).

Ties may be broken arbitrarily throughout. If the naming satisfies \condK,
then line~\ref{line:shared} always finds an EFX allocation, and so does
line~\ref{line:enumerate} whenever $\Rebuild$ is called
(Section~\ref{sec:correctness}). For other namings, either search may fail; in
this case the algorithm stops and reports failure, and a call of $\Solve$
reports failure if its recursive call does. This is only used in
Section~\ref{sec:time}.

\section{Correctness}
\label{sec:correctness}

In this section we assume that the naming $a$, $b$, $c$ satisfies \condK{}
and prove the following proposition.

\begin{proposition}
\label{prop:correct}
$\Solve(M)$ returns an EFX allocation of $M$.
\end{proposition}

The proof is by induction on $m$. If $M=\varnothing$, the three empty bundles
form an EFX allocation. Let $m\geq1$, and assume that the proposition holds for
all instances with fewer chores whose naming satisfies \condK. By
Lemma~\ref{lem:hereditary}(a), this applies to every proper subset of $M$, so
every recursive call of $\Solve$ made by $\Solve(M)$ returns an EFX
allocation.

\subsection{Shared Cheapest Chores}
\label{subsec:shared}

The following lemma does not need condition~\condK. It is the case of three
agents of a lemma of Kobayashi, Mahara, and
Sakamoto~\cite[Lemma~4.2]{KobayashiMaharaSakamotoArXiv}; we include a proof to
keep the paper self-contained.

\begin{lemma}
\label{lem:shared}
Let $e\in M$ be a cheapest chore in $M$ of two distinct agents $p$ and $q$,
and let $Y$ be an EFX allocation of $M\setminus\{e\}$. Then $e$ can be added to
a bundle of $Y$, and the bundles reassigned, so that the result is an EFX
allocation of $M$.
\end{lemma}

\begin{proof}
Let $r$ be the third agent, and let $P_p$, $P_q$, $P_r$ be the bundles of
$p$, $q$, $r$ in $Y$. Each of $p$ and $q$ \emph{points to} the agent that holds
a bundle of minimum cost for it in $Y$; if there are several, it points to one
of them. Since $e$ is a cheapest chore of $p$ in $M$, \eqref{eq:tau-add} gives
$\tau_p(P\cup\{e\})=p(P)$ for every bundle $P$ of $Y$, and similarly for $q$.

\emph{Case~1: $p$ points to itself, or $q$ points to itself, or $p$ and $q$
point to each other.} The agents on this cycle exchange their bundles along
the cycle, so that each of them takes the bundle it points to; the other
agents keep their bundles. Let $u$ be an agent on the cycle and $P$ the bundle
it takes, and add $e$ to $P$. Then $\tau_u(P\cup\{e\})=u(P)$, which is at most
the cost for $u$ of each other bundle, since $P$ has minimum cost for $u$ in
$Y$ and the other bundles are unchanged. If there is a second agent on the
cycle, it takes a bundle of minimum cost for it in $Y$; this bundle is
unchanged and the other bundles did not become cheaper, so it accepts its
bundle by Lemma~\ref{lem:accept}(a). Each agent off the cycle keeps its bundle,
which is unchanged, and accepts it by Lemma~\ref{lem:accept}(c).

\emph{Case~2: otherwise.} Then neither $p$ nor $q$ points to itself, and they
do not point to each other. So each of $p$ and $q$ points either to $r$ or to
the other one of $p$ and $q$, which in turn points to $r$. First add $e$ to
$P_r$ and keep the assignment. If $r$ accepts $P_r\cup\{e\}$, the allocation
is EFX, since $p$ and $q$ keep their unchanged bundles. Otherwise
$\tau_r(P_r\cup\{e\})>\min\{r(P_p),r(P_q)\}$. Let $W\in\{P_p,P_q\}$ be a bundle
with $r(W)=\min\{r(P_p),r(P_q)\}$. Then
$r(W)<\tau_r(P_r\cup\{e\})\leq r(P_r\cup\{e\})$, so $W$ has minimum cost for $r$
in the partition $(P_p,P_q,P_r\cup\{e\})$. Let $w\in\{p,q\}$ be the agent
holding $W$, and let $w=u_1,u_2,\ldots,u_s$ be the agents on the path of
pointers from $w$ to $r$, where $u_s$ points to $r$ and $s\in\{1,2\}$. Reassign
the bundles as follows: $u_1,\ldots,u_{s-1}$ each take the bundle they point
to, $u_s$ takes $P_r\cup\{e\}$, $r$ takes $W$, and the agent not on the path,
if any, keeps its bundle. Agent $r$ accepts $W$ by Lemma~\ref{lem:accept}(a).
Agent $u_s$ accepts $P_r\cup\{e\}$, since
$\tau_{u_s}(P_r\cup\{e\})=u_s(P_r)$ and $P_r$ has minimum cost for $u_s$ in
$Y$. If $s=2$, agent $u_1$ takes $P_{u_2}$, which has minimum cost for $u_1$ in
$Y$ and is unchanged, so $u_1$ accepts it by Lemma~\ref{lem:accept}(a). If
$s=1$, the agent of $\{p,q\}$ not on the path keeps its unchanged bundle and
accepts it by Lemma~\ref{lem:accept}(c). \qed
\end{proof}

By Lemma~\ref{lem:shared} and the induction hypothesis,
line~\ref{line:shared} of $\Solve(M)$ finds an EFX allocation of $M$ if some
chore is a cheapest chore in $M$ of two agents.

\subsection{Markers and Peeling}
\label{subsec:peeling}

From now on we assume that no chore is a cheapest chore in $M$ of two agents,
and we let $x,y,z$, $E$, $T$, $k$ and $h_1,\ldots,h_k$ be as in $\Solve(M)$.
For $0\leq j\leq k$ let
\[
  T_j=E\cup\{h_1,\ldots,h_j\},\qquad
  C_j=c(T_j),\qquad
  G_j=M\setminus T_j,
\]
so that $T=T_k$ and the core is $G=G_k$. We write $C=C_k=c(T)$ and
$K=G_0=M\setminus E$.

\begin{lemma}
\label{lem:peeling}
\begin{enumerate}
\item[(a)] The markers $x,y,z$ are distinct, $c(x)>c(y)$, and $C_0>0$.
\item[(b)] For $1\leq j\leq k$, the chore $h_j$ has minimum cost for $c$ in
  $G_{j-1}$, and $c(h_j)<C_{j-1}$.
\item[(c)] $c(g)\geq C$ for every $g\in G$, and $c(t)\leq C$ for every
  $t\in T$.
\end{enumerate}
\end{lemma}

\begin{proof}
(a) No chore is a cheapest chore of two agents, so the markers are distinct,
and $x$ is not a cheapest chore of $c$; hence $c(x)>c(y)\geq0$ and
$C_0\geq c(x)>0$.
(b) In iteration $j$ of the loop in line~\ref{line:peel}, $T=T_{j-1}$, and
$h_j$ is a chore of $M\setminus T_{j-1}=G_{j-1}$ of minimum cost for $c$, whose
cost is smaller than $c(T_{j-1})=C_{j-1}$ by the loop condition.
(c) If $G\neq\varnothing$, the loop stopped because every chore of $G$ costs at
least $c(T)=C$ for $c$. The second claim holds as costs are nonnegative. \qed
\end{proof}

Since $|T|\geq3$, the core $G$ is a proper subset of $M$, and by the induction
hypothesis $X=\Solve(G)$ is an EFX allocation of $G$.

\subsection{Reinsertion}
\label{subsec:reinsertion}

Consider the call $\Reinsert(X,T,(h_1,\ldots,h_k),E)$. Before each iteration
of its loop, $Y$ is an allocation of $G\cup S$, where $S\subseteq T$ is the set
of chores inserted so far, and the bundles of $Y$ arise from those of $X$ by
adding the chores of $S$. In particular, intersecting the bundles of $Y$ with
$G$ gives the bundles of $X$.

\begin{lemma}
\label{lem:step}
Suppose that, before some iteration, $Y$ is an EFX allocation of $G\cup S$.
Let $t$ be the chore inserted in this iteration, let $A$ be the bundle of $c$,
and let $L$ and $H$ be the other two bundles, with $c(L)\leq c(H)$. Then
$c(t)\leq c(g)$ for every $g\in G\cup S$, and the following hold.
\begin{enumerate}
\item[(a)] If $c(A)\leq c(L)$, then adding $t$ to $A$ gives an EFX allocation
  of $G\cup S\cup\{t\}$.
\item[(b)] If $c(A)>c(L)$, then in the partition $(A,L\cup\{t\},H)$, agent $c$
  accepts $A$ and $L\cup\{t\}$, and the agent that holds $H$ in $Y$ accepts
  $H$.
\item[(c)] If $c(A)>c(L)$ and no assignment that gives $A$ or $L\cup\{t\}$ to
  $c$ makes $(A,L\cup\{t\},H)$ an EFX allocation, then for $i\in\{a,b\}$
  \begin{equation}
    \tau_i(A)>i(H)
    \quad\text{and}\quad
    \tau_i(L\cup\{t\})>i(H),
    \label{eq:blocked-ab}
  \end{equation}
  and
  \begin{equation}
    c(L)<c(A)
    \quad\text{and}\quad
    c(H)\leq c(L)+c(t).
    \label{eq:blocked-c}
  \end{equation}
\end{enumerate}
\end{lemma}

\begin{proof}
Chores of $G$ cost at least $C\geq c(t)$ for $c$ by
Lemma~\ref{lem:peeling}(c), and the chores of $S$ were inserted before $t$, in
order of nonincreasing cost for $c$. This proves the first claim.

(a) By~\eqref{eq:tau-add}, $\tau_c(A\cup\{t\})=c(A)\leq c(L)\leq c(H)$. The
other two agents accept their bundles by Lemma~\ref{lem:accept}(c).

(b) Since $Y$ is EFX, $\tau_c(A)\leq\min\{c(L),c(H)\}\leq c(L\cup\{t\})$, so
$c$ accepts $A$. By~\eqref{eq:tau-add}, $\tau_c(L\cup\{t\})=c(L)$, and
$c(L)<c(A)$ and $c(L)\leq c(H)$, so $c$ accepts $L\cup\{t\}$. The agent holding
$H$ accepts $H$ by Lemma~\ref{lem:accept}(c).

(c) Let $\ell$ and $\eta$ be the agents that hold $L$ and $H$ in $Y$, so that
$\{\ell,\eta\}=\{a,b\}$. If $\ell$ accepted a bundle $P\in\{A,L\cup\{t\}\}$,
then letting $\ell$ take $P$, $c$ take the other bundle of $\{A,L\cup\{t\}\}$,
and $\eta$ take $H$ would give an EFX allocation by~(b), contrary to the
assumption. So $\ell$ accepts neither $A$ nor $L\cup\{t\}$. By
Lemma~\ref{lem:accept}(a), $\ell$ accepts exactly one bundle, namely $H$, and
Lemma~\ref{lem:accept}(b) gives~\eqref{eq:blocked-ab} for $i=\ell$. Similarly,
if $\eta$ accepted a bundle $P\in\{A,L\cup\{t\}\}$, then letting $\eta$ take
$P$, $c$ take the other bundle, and $\ell$ take $H$ would give an EFX
allocation. So $\eta$ also accepts exactly one bundle, namely $H$ by~(b), and
\eqref{eq:blocked-ab} holds for $i=\eta$. The first inequality
of~\eqref{eq:blocked-c} is the assumption $c(A)>c(L)$. For the second, the
second inequality of~\eqref{eq:blocked-ab} for $i=a$ and $i=b$ is the premise
of~\condK{} for the disjoint sets $U=L\cup\{t\}$ and $V=H$, so
$c(L)+c(t)\geq c(H)$. \qed
\end{proof}

\begin{lemma}
\label{lem:blocked}
If an iteration of $\Reinsert$ fails, then the partition of $X$ is balanced for
$c$.
\end{lemma}

\begin{proof}
Consider the iteration that fails; $\Reinsert$ stops after it. All earlier
iterations either added the new chore as in Lemma~\ref{lem:step}(a) or chose an
EFX assignment, so $Y$ is an EFX allocation of $G\cup S$ before this iteration,
and
Lemma~\ref{lem:step}(c) applies; we use its notation and write $l=c(L)$.
The bundles of $X$ are $A_0=A\cap G$, $L_0=L\cap G$ and $H_0=H\cap G$, and the
chores of $A\setminus A_0$, $L\setminus L_0$ and $H\setminus H_0$ belong to
$S$. Since $S\cup\{t\}\subseteq T$, we have $c(S)+c(t)\leq C$.
By~\eqref{eq:blocked-c}, $l\leq c(H)\leq l+c(t)$. Hence
\begin{equation}
  l-c(S)\leq c(L_0)\leq l
  \quad\text{and}\quad
  l-c(S)\leq c(H_0)\leq l+c(t),
  \label{eq:window}
\end{equation}
so $c(L_0)$ and $c(H_0)$ lie in the interval $I=[\,l-c(S),\,l+c(t)\,]$, whose
length is $c(S)+c(t)\leq C$. Every chore of $G$ costs at least $C$ for $c$
(Lemma~\ref{lem:peeling}(c)), so every nonempty bundle $P$ of $X$ satisfies
\begin{equation}
  \tau_c(P)\leq c(P)-C.
  \label{eq:core-tau}
\end{equation}
An empty bundle is accepted by $c$, since $\tau_c(\varnothing)=0$.

\emph{Case~1: $A$ contains a chore of $S$.} Then $A\setminus A_0$ is nonempty,
so $\min_{g\in A}c(g)\leq c(A\setminus A_0)$ and
$c(A_0)=c(A)-c(A\setminus A_0)\leq\tau_c(A)\leq l$, where the last inequality
holds because $Y$ is EFX. Moreover $c(A_0)\geq c(A)-c(S)>l-c(S)$
by~\eqref{eq:blocked-c}. So the costs for $c$ of all three bundles of $X$ lie
in $I$, and any two of them differ by at most $C$. By~\eqref{eq:core-tau},
$\tau_c(P)\leq c(P)-C\leq c(P')$ for every nonempty bundle $P$ of $X$ and every
other bundle $P'$ of $X$. So $c$ accepts every bundle of $X$.

\emph{Case~2: $A$ contains no chore of $S$.} We first show that $A$ is the
bundle that $c$ holds in $X$. Consider the earlier iterations. In an iteration
as in Lemma~\ref{lem:step}(a), the inserted chore is added to the bundle of
$c$. In an iteration as in Lemma~\ref{lem:step}(b), agent $c$ receives either
its previous bundle or the bundle that has just received the inserted chore.
Chores are never removed. Hence, once the bundle of $c$ contains an inserted
chore, this remains true in all later iterations. Since $A$ contains no
inserted chore, no earlier iteration added a chore to the bundle of $c$ or gave
$c$ a different bundle. So $A=A_0$ is the bundle of $c$ in $X$, and $c$ accepts
it because $X$ is EFX. Now let $P\in\{L_0,H_0\}$ be nonempty, and let $P'$ be
the other bundle of $\{L_0,H_0\}$. By~\eqref{eq:window}
and~\eqref{eq:core-tau}, $\tau_c(P)\leq c(P)-C\leq c(P')$. Moreover, since
$c(t)\leq C$,
\[
  \tau_c(P)\leq c(P)-C\leq l+c(t)-C\leq l<c(A)=c(A_0)
\]
by~\eqref{eq:blocked-c}. So $c$ accepts $L_0$ and $H_0$ as well. \qed
\end{proof}

\subsection{Rebuilding}
\label{subsec:rebuilding}

Suppose that $\Reinsert$ calls $\Rebuild$. Let $Q_k$ be the partition of $X$,
which is a partition of $G=G_k$. For $j=k,k-1,\ldots,1$, $\Rebuild$ adds $h_j$
to a cheapest bundle of $Q_j$ for $c$; call the resulting partition $Q_{j-1}$.
It is a partition of $G_j\cup\{h_j\}=G_{j-1}$. By Lemma~\ref{lem:blocked},
$Q_k$ is balanced for $c$. Since $h_j$ has minimum cost for $c$ in $G_{j-1}$
(Lemma~\ref{lem:peeling}(b)), Lemma~\ref{lem:balanced-add} shows by induction
that $Q_j$ is balanced for $c$ for $j=k,k-1,\ldots,0$. In particular, $Q_0$ is
a partition of $K=M\setminus E$ that is balanced for $c$. The candidates in
line~\ref{line:enumerate} of $\Rebuild$ are the $162$ allocations obtained from
$Q_0$ by adding $x$, $y$, $z$ to bundles and choosing an assignment.

\begin{definition}
\label{def:separated}
Let $0\leq j\leq k$. A partition $Q$ of $G_j$ is \emph{$j$-separated} if it has
a unique cheapest bundle $R$ for $c$, and every other bundle $P$ of $Q$
satisfies
\begin{equation}
  \tau_a(P)>a(R)+a(T_j)
  \quad\text{and}\quad
  \tau_b(P)>b(R)+b(T_j).
  \label{eq:separated}
\end{equation}
\end{definition}

\begin{lemma}
\label{lem:markers}
Let $Q$ be a partition of $K$ that is balanced for $c$. If none of the $162$
allocations obtained from $Q$ by adding $x$, $y$, $z$ to bundles and choosing
an assignment is EFX, then $Q$ is $0$-separated.
\end{lemma}

\begin{proof}
Recall that $x$, $y$ and $z$ are cheapest chores in $M$ of $a$, $c$ and $b$,
respectively. Let $R$ be a cheapest bundle of $Q$ for $c$, and let $Q'$ be the
partition of $K\cup\{y\}$ obtained by adding $y$ to $R$. By
Lemma~\ref{lem:balanced-add}, $Q'$ is balanced for $c$. Every allocation
considered below is obtained from $Q'$ by adding $x$ and $z$ to bundles and
choosing an assignment, so it is one of the $162$ allocations and is not EFX.
In each of them, $c$ takes a bundle of $Q'$ to which neither $x$ nor $z$ is
added, and $c$ accepts it by Lemma~\ref{lem:accept}(c). By~\eqref{eq:tau-add},
$\tau_a(P\cup\{x\})=a(P)$ for every $P\subseteq M\setminus\{x\}$ and
$\tau_b(P\cup\{z\})=b(P)$ for every $P\subseteq M\setminus\{z\}$. All bundles
below are bundles of $Q'$.

\emph{Step~1: $a$ and $b$ have the same unique cheapest bundle $B$ in $Q'$.}
Let $P_a$ and $P_b$ be bundles of minimum cost for $a$ and for $b$,
respectively, and suppose that $P_a\neq P_b$. Let $a$ take $P_a\cup\{x\}$, $b$
take $P_b\cup\{z\}$, and $c$ take the third bundle. Then $a$ accepts its bundle,
since $\tau_a(P_a\cup\{x\})=a(P_a)$ is at most the cost for $a$ of each other
bundle, and $b$ accepts its bundle for the same reason. So the allocation is
EFX, a contradiction. Hence every bundle of minimum cost for $a$ coincides
with every bundle of minimum cost for $b$, which proves Step~1.

\emph{Step~2: every bundle $P\neq B$ satisfies $a(P)>a(B)+a(z)$ and
$b(P)>b(B)+b(x)$.} Suppose that $a(P)\leq a(B)+a(z)$ for some $P\neq B$. Let
$P^*$ be a bundle of minimum cost for $a$ among the two bundles other than $B$,
and let $P''$ be the remaining bundle. Then $a(P^*)\leq a(B)+a(z)$. Let $a$
take $P^*\cup\{x\}$, $b$ take $B\cup\{z\}$, and $c$ take $P''$. Agent $a$
accepts, since $\tau_a(P^*\cup\{x\})=a(P^*)$ is at most $a(P'')$ and at most
$a(B\cup\{z\})$. Agent $b$ accepts, since $\tau_b(B\cup\{z\})=b(B)$ is smaller
than $b(P^*)$ and $b(P'')$ by Step~1. This allocation is EFX, a contradiction.
The second inequality follows in the same way, with the roles of $a$ and $b$
and of $x$ and $z$ exchanged.

\emph{Step~3: every bundle $P\neq B$ satisfies $\tau_a(P)>a(B)+a(z)$ and
$\tau_b(P)>b(B)+b(x)$.} Let $P'$ be the third bundle, different from $B$ and
$P$. Let $b$ take $B\cup\{x,z\}$, $a$ take $P$, and $c$ take $P'$. Agent $b$
accepts, since $\tau_b(B\cup\{x,z\})=b(B)+b(x)$, which is smaller than $b(P)$
and $b(P')$ by Step~2. The allocation is not EFX, so $a$ does not accept $P$:
$\tau_a(P)>\min\{a(B\cup\{x,z\}),a(P')\}$. Here
$a(B\cup\{x,z\})\geq a(B)+a(z)$, and $a(P')>a(B)+a(z)$ by Step~2. So
$\tau_a(P)>a(B)+a(z)$. The second inequality follows in the same way, with $a$
taking $B\cup\{x,z\}$ and $b$ taking $P$.

\emph{Step~4: $B=R\cup\{y\}$.} Suppose not. Then $B$ is a bundle of $Q$, and
the third bundle $P$ of $Q'$ differs from $B$ and from $R\cup\{y\}$. By Step~3,
$\tau_a(P)>a(B)+a(z)$, in particular $P\neq\varnothing$, so
$a(P)\geq\tau_a(P)+a(x)>a(B\cup\{x,z\})$, and likewise $b(P)>b(B\cup\{x,z\})$.
Let $a$ take $R\cup\{y\}$, $b$ take $B\cup\{x,z\}$, and $c$ take $P$. As in
Step~3, $b$ accepts. Hence $a$ does not accept $R\cup\{y\}$, that is,
\[
  \tau_a(R\cup\{y\})>\min\{a(B\cup\{x,z\}),a(P)\}=a(B\cup\{x,z\}).
\]
Exchanging the roles of $a$ and $b$ gives
$\tau_b(R\cup\{y\})>b(B\cup\{x,z\})$. These two inequalities form the premise
of~\condK{} for the disjoint sets $U=R\cup\{y\}$ and $V=B\cup\{x,z\}$, so
\[
  c(R)+c(y)\geq c(B)+c(x)+c(z)>c(B)+c(y),
\]
where the last inequality uses $c(x)>c(y)$ (Lemma~\ref{lem:peeling}(a)). Thus
$c(R)>c(B)$, which contradicts the choice of $R$ as a cheapest bundle of $Q$
for $c$.

\emph{Step~5: both bundles $P$ of $Q$ other than $R$ satisfy
$\tau_a(P)>a(R)+a(E)$ and $\tau_b(P)>b(R)+b(E)$.} By Step~4, these two bundles
are the bundles of $Q'$ other than $B=R\cup\{y\}$; call them $P_1$ and $P_2$.
By Step~3, $\tau_a(P_s)>a(R)+a(y)+a(z)$, so $P_s\neq\varnothing$ and
$a(P_s)\geq\tau_a(P_s)+a(x)>a(R\cup E)$; likewise $b(P_s)>b(R\cup E)$, for
$s=1,2$. Let $b$ take $R\cup E$, $a$ take $P_1$, and $c$ take $P_2$. Agent $b$
accepts, since $\tau_b(R\cup E)\leq b(R\cup E)$, which is smaller than $b(P_1)$
and $b(P_2)$. Hence $a$ does not accept $P_1$:
$\tau_a(P_1)>\min\{a(R\cup E),a(P_2)\}=a(R\cup E)$. Exchanging $P_1$ and $P_2$,
and exchanging $a$ and $b$, gives the claim.

\emph{Step~6: $Q$ is $0$-separated.} Let $P$ be a bundle of $Q$ other than $R$.
By Step~5, the premise of~\condK{} holds for the disjoint sets $U=P$ and
$V=R\cup E$, so $c(P)\geq c(R)+c(E)=c(R)+C_0>c(R)$ by
Lemma~\ref{lem:peeling}(a). So $R$ is the unique cheapest bundle of $Q$ for
$c$. Since $T_0=E$, Step~5 is~\eqref{eq:separated} for $j=0$. \qed
\end{proof}

\begin{lemma}
\label{lem:propagate}
Let $1\leq j\leq k$. If $Q_{j-1}$ is $(j-1)$-separated, then $Q_j$ is
$j$-separated.
\end{lemma}

\begin{proof}
Let $R$ be the unique cheapest bundle of $Q_{j-1}$ for $c$, and let $P$ be one
of the other two bundles. The sets $P$ and $R\cup T_{j-1}$ are disjoint, since
$P$ and $R$ are different bundles of a partition of $G_{j-1}=M\setminus
T_{j-1}$. By~\eqref{eq:separated} for $j-1$, they satisfy the premise
of~\condK, so $c(P)\geq c(R)+C_{j-1}$. In particular $P\neq\varnothing$.
Since $Q_{j-1}$ is balanced for $c$, $\tau_c(P)\leq c(R)$, and therefore
\[
  \min_{g\in P}c(g)=c(P)-\tau_c(P)\geq C_{j-1}>c(h_j)
\]
by Lemma~\ref{lem:peeling}(b). So $h_j\notin P$. As $h_j\in G_{j-1}$, it
follows that $h_j\in R$. Since $Q_{j-1}$ arises from $Q_j$ by adding $h_j$ to
one bundle, the bundles of $Q_j$ are $R'=R\setminus\{h_j\}$ and the two bundles
$P$ of $Q_{j-1}$ other than $R$. Now $c(R')\leq c(R)<c(R)+C_{j-1}\leq c(P)$,
because $C_{j-1}\geq C_0>0$. So $R'$ is the unique cheapest bundle of $Q_j$ for
$c$. Finally, for $i\in\{a,b\}$,
\[
  \tau_i(P)>i(R)+i(T_{j-1})=i(R')+i(h_j)+i(T_{j-1})=i(R')+i(T_j).
\]
So $Q_j$ is $j$-separated. \qed
\end{proof}

\begin{lemma}
\label{lem:core}
$Q_k$ is not $k$-separated.
\end{lemma}

\begin{proof}
Suppose that $Q_k$ is $k$-separated, with unique cheapest bundle $R$ for $c$.
For each bundle $P\neq R$ of $Q_k$, \eqref{eq:separated} gives
$\tau_a(P)>a(R)+a(T)\geq a(R)$, so $a$ does not accept $P$; likewise $b$ does
not accept $P$. But $Q_k$ is the partition of the EFX allocation $X$, in which
$a$ and $b$ hold different bundles and accept them. So one of them holds and
accepts a bundle $P\neq R$, a contradiction. \qed
\end{proof}

\subsection{Proof of Proposition~\ref{prop:correct}}
\label{subsec:correct-proof}

We continue the induction step. If some chore is a cheapest chore in $M$ of two
agents, $\Solve(M)$ returns an EFX allocation by Section~\ref{subsec:shared}.
Otherwise $X=\Solve(G)$ is an EFX allocation of $G$
(Section~\ref{subsec:peeling}), and $\Solve(M)$ returns the result of
$\Reinsert$. By Lemma~\ref{lem:step}(a) and~(b), each iteration of $\Reinsert$
that does not fail turns an EFX allocation of $G\cup S$ into an EFX allocation
of $G\cup S\cup\{t\}$. So if no iteration fails, $\Reinsert$ returns an EFX
allocation of $G\cup T=M$. Otherwise $\Reinsert$ calls $\Rebuild$, and by
Section~\ref{subsec:rebuilding} the partition $Q_0$ of $K$ is balanced for $c$.
Suppose that none of the $162$ candidates in line~\ref{line:enumerate} is EFX.
Then $Q_0$ is $0$-separated by Lemma~\ref{lem:markers}, and $Q_k$ is
$k$-separated by Lemma~\ref{lem:propagate}, which contradicts
Lemma~\ref{lem:core}. Hence $\Rebuild$ returns an EFX allocation of
$K\cup E=M$. This completes the induction and the proof of
Proposition~\ref{prop:correct}. \qed

\section{Running Time}
\label{sec:time}

We count arithmetic operations (additions and subtractions) and comparisons
of numbers, each at unit cost. An allocation is stored as three lists of
chores, one for each bundle, together with the nine sums $i(P)$ and the nine
minima $\min_{g\in P}i(g)$ for the agents $i$ and the bundles $P$, where the
minimum of an empty bundle is $+\infty$. From these numbers, whether an agent
accepts a bundle is decided with $O(1)$ operations, since
$\tau_i(P)=i(P)-\min_{g\in P}i(g)$ for $P\neq\varnothing$. Adding a chore to a
bundle updates three sums and three minima with $O(1)$ operations, and whether
an allocation of $S$ given only by its three lists is EFX can be decided with
$O(|S|)$ operations by computing these numbers.

\begin{proposition}
\label{prop:time}
For every naming of the agents, Algorithm~\ref{alg:main} on input $M$ stops
after $O(m^2)$ operations, either with an allocation of $M$ or with a report
of failure.
\end{proposition}

\begin{proof}
We sort $M$ once by cost for $c$, with $O(m\log m)$ comparisons, and pass to
each call of $\Solve(S)$ the chores of $S$ in this order; a call obtains the
order for its recursive call by deleting chores from its own list, with
$O(|S|)$ operations. Each call of $\Solve(S)$ makes at most one recursive call,
on a set with fewer chores, so there are at most $m+1$ calls. We show that each
call uses $O(|S|)$ operations apart from its recursive call; this gives the
bound $O(m^2)$.

Finding the cheapest chores of the three agents in $S$ and testing whether two
agents share one takes $O(|S|)$ operations, and line~\ref{line:shared} tests
$18$ candidates with $O(1)$ operations each. The loop in line~\ref{line:peel}
scans the sorted list of $S\setminus E$ once and maintains $c(T)$, so it takes
$O(|S|)$ operations. In $\Reinsert$, the order of $T$ by nonincreasing cost for
$c$ is obtained by reversing the list $h_1,\ldots,h_k$ and merging it with the
three markers; the costs $c(h_1)\leq\cdots\leq c(h_k)$ are nondecreasing,
since each $h_j$ has minimum cost for $c$ in $G_{j-1}\supseteq G_j$. Copying $X$ takes
$O(|S|)$ operations, and each iteration takes $O(1)$ operations: it determines
$A$, $L$ and $H$ from the stored sums, adds one chore, and tests at most four
assignments. $\Rebuild$ is called at most once per call of $\Solve$. It adds
$k$ chores to bundles with $O(1)$ operations each, and it tests the $162$
candidates with $O(1)$ operations each, since the numbers of a candidate are
obtained from those of $Q$ by adding three chores. Writing out the returned
allocation takes $O(|S|)$ operations. \qed
\end{proof}

\begin{proof}[of Theorem~\ref{thm:K}]
This follows from Propositions~\ref{prop:correct} and~\ref{prop:time}. \qed
\end{proof}

\begin{proof}[of Theorem~\ref{thm:rank}]
By Proposition~\ref{prop:rank}, some naming of the agents satisfies \condK, so
an EFX allocation exists by Theorem~\ref{thm:K}. To compute one without knowing
the naming, run Algorithm~\ref{alg:main} for each of the three choices of the
agent named $c$, and check each returned allocation with $O(m)$ operations.
Since \condK{} is symmetric in $a$ and $b$, one of the three runs uses a naming
that satisfies \condK{} and returns an EFX allocation by
Proposition~\ref{prop:correct}. By Proposition~\ref{prop:time}, the three runs
take $O(m^2)$ operations in total. \qed
\end{proof}

All numbers compared by the algorithm are sums or differences of sums of input
costs. So, for rational input, the bit length of every number that occurs is
polynomial in the size of the input.

\section{Discussion}
\label{sec:discussion}

\paragraph{Four or more agents.}
For every $n\geq4$, He and Tao~\cite{HeTao2026} gave an instance with $n$
agents and additive costs that has no EFX allocation and in which there are
only two different cost functions among the agents. The $n\times m$ cost
matrix of such an instance has only two distinct rows and therefore rank at
most two. So Theorem~\ref{thm:rank} does not extend to more than three agents.

\paragraph{Relation to other results for three agents.}
As noted after Theorem~\ref{thm:rank}, the cases (i) and (ii) of
Proposition~\ref{prop:rank} are easy or follow
from~\cite{KobayashiMaharaSakamoto2025}. An instance with only two types of
chores has at most two distinct columns, so its cost matrix has rank at most
two; for three agents, Theorem~\ref{thm:rank} therefore contains the result of
Aziz, Lindsay, Ritossa, and Suzuki~\cite{AzizEtAl2023}. Case~(iii) contains
instances that are covered by none of the results mentioned in
Section~\ref{subsec:related}. For example, let
$a=(1,2,5)$, $b=(6,3,1)$ and $c=a+b=(7,5,6)$ on three chores, and take $k\geq3$
copies of each chore. The resulting cost matrix has rank two and three
distinct columns, and each agent has three distinct costs. Any two of the
agents order some two chores in strictly opposite ways: chores $1$ and $2$ for
$a$ and $b$, and for $a$ and $c$, and chores $2$ and $3$ for $b$ and $c$. So no
two agents order the chores in the same way, the costs are not personalized
bi-valued, and $m=3k\geq9$; hence none
of~\cite{AzizEtAl2023,KobayashiMaharaSakamoto2025,Zhang2026} applies. Conversely, instances with
identically ordered agents, with personalized bi-valued costs, or with few
chores can have cost matrices of rank three, so Theorem~\ref{thm:rank} does
not contain these results either. Proposition~\ref{prop:approx} shows that
Theorem~\ref{thm:K} applies to some matrices of rank three.

\paragraph{Open questions.}
Every cost matrix of an instance with three agents has rank at most three, so
the general case for three agents is the case of rank three. The proof of
Theorem~\ref{thm:K} uses condition~\condK{} only for pairs $(U,V)$ of special
forms: $(L\cup\{t\},H)$ in Lemma~\ref{lem:step}, $(R\cup\{y\},B\cup\{x,z\})$
and $(P,R\cup E)$ in Lemma~\ref{lem:markers}, and $(P,R\cup T_{j-1})$ in
Lemma~\ref{lem:propagate}. It would be interesting to find weaker conditions
under which these steps, or replacements for them, still go through, and to
see how far towards the general case the approach of markers, peeling and
rebuilding can be taken.

We do not know the complexity of deciding whether the agents of a given
instance can be named so that \condK{} holds. The problem is in coNP, since
for each of the three choices of $c$, a pair $(U,V)$ that violates \condK{}
can be checked in polynomial time.

For goods, EFX allocations exist for any number of agents with at most three
types of additive valuations~\cite{Mahara2023,HVEtAl2025}. We do not know
whether they exist for any number of agents when the valuation matrix has rank
at most two.

\begin{credits}
\subsubsection{\ackname}
The author thanks Zihe Wang for valuable suggestions at an early stage of this
work, and Hongkai Lu, a friend of the author, for encouragement and for
material support in completing it.

\subsubsection{Use of AI tools.}
Large language models, used as agents under the author's direction, were used
to develop and draft the arguments and the text of this paper and to review
the drafts. The author has checked all mathematical proofs and takes full
responsibility for the content. This statement follows the recommendations of
the Leiden declaration on artificial intelligence and
mathematics~\cite{LeidenDeclaration2026}.
\end{credits}

\bibliographystyle{splncs04}
\bibliography{refs}

\end{document}